\documentclass[dvipsnames]{article}
\usepackage[T1]{fontenc}
\usepackage{colm2024_conference}
\usepackage{graphicx}
\usepackage{tcolorbox}
\usepackage{enumitem}
\usepackage{amsmath,amssymb}
\usepackage{microtype}
\usepackage{booktabs}
\usepackage{multirow}
\usepackage{array}
\usepackage{xcolor}
\usepackage{tikz}
\usepackage{pgfplots}
\pgfplotsset{compat=1.18}
\usetikzlibrary{arrows.meta,positioning,shapes.geometric,fit,backgrounds}
\usepackage{hyperref}
\hypersetup{colorlinks=true,linkcolor=NavyBlue,citecolor=NavyBlue,urlcolor=NavyBlue}

\renewcommand{\headrulewidth}{0pt}
\fancypagestyle{firstpage}{
  \fancyhf{}
  \fancyhead[L]{%
    \raisebox{1mm}{\includegraphics[height=10mm]{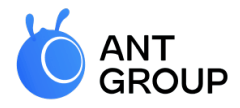}}%
    \hspace{1.5mm}%
    \includegraphics[height=12mm]{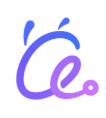}}
  \fancyfoot[C]{\thepage}
  \renewcommand{\headrulewidth}{0.4pt}
}

\newcommand{\bench}{\textsc{MedSWE-Bench}}
\newcommand{\forge}{\textsc{MedCarve}}
\newcommand{\agent}[1]{\textsc{#1}}

\makeatletter
\renewcommand{\@maketitle}{%
  \begingroup
  \parindent=0pt
  \parskip=0pt
  \centering
  {\Large\bfseries\@title\par}%
  \vspace{12pt}%
  {\@author\par}%
  \endgroup
  \vspace{14pt}%
  \thispagestyle{firstpage}%
}
\makeatother

\title{\bench{}: A Benchmark for Biomedical Software Engineering Agents}
\author{%
  {\rmfamily\bfseries\fontsize{10}{13}\selectfont
    ZhaoYang Zhu\textsuperscript{*},
    Sicong Li\textsuperscript{*},
    Zihan Liao\textsuperscript{*},
    Luyao Ma,
    Zhihua Zhang,
    Lei Liu\textsuperscript{$\dagger$}, \\[1pt]
    Yue Shen, Jian Wang, Jinjie Gu\endgraf}%
  \vspace{5pt}%
  {\rmfamily\mdseries\fontsize{8}{10}\selectfont
    \textsuperscript{*}Equal contribution,\quad
    \textsuperscript{$\dagger$}Corresponding author\endgraf}%
  \vspace{5pt}%
  {\rmfamily\bfseries\fontsize{9}{11}\selectfont
    Ant Healthcare, Ant Group\endgraf}%
  \vspace{3pt}%
  {\mdseries\fontsize{8.5}{10}\selectfont
    \texttt{zhuzhaoyang.zzy@antgroup.com, liulei1497@gmail.com}\endgraf}%
}

\begin{document}
\maketitle

% \begin{tcolorbox}[colback=blue!5!white,colframe=blue!20!white,boxrule=2pt,arc=3mm]
\begin{abstract}
\vspace{5pt}
Subtle implementation errors in biomedical software can silently invalidate scientific and clinical conclusions without triggering runtime failures. Existing software engineering benchmarks do not capture this failure mode well: many are mined from historical GitHub pull requests, exposing coupled \texttt{(issue, diff, test)} triples to pretraining leakage, while biomedical agent benchmarks largely omit multilingual, repository-level engineering and often rely on shallow tests or weak sandboxing. To this end, we introduce \textbf{\bench{}}, a benchmark of \textbf{81} feature-level biomedical software engineering tasks drawn from \textbf{33} open-source repositories, spanning \textbf{8} translational biomedical domains and \textbf{8} programming languages. To construct \bench{}, we develop \textbf{\forge{}}, a multi-agent framework that extracts tasks directly from live repositories, stress-tests contract-grounded scientific oracles against plausible domain misconceptions under formula-free prompts, and evaluates patches in history-stripped, offline containers. Across six frontier reasoning models, biomedical software engineering remains challenging: the best-performing models, \texttt{GPT-6.2 Sol} and \texttt{Claude Fable 5}, achieve only \textbf{49.4\%} and \textbf{45.7\%} accuracy. Open-source models trail proprietary systems by \textbf{3.1$\times$} in accuracy while consuming \textbf{27$\times$} more tokens per successful solve, and \textbf{33.3\%} of tasks are solved by no model. Trajectory-level auditing shows that localization is rarely the primary bottleneck; instead, \textbf{86.1\%} of true failures stem from scientific identification and realization, yielding \emph{silently broken} patches where over \textbf{80\%} of scientific failures pass the agents' own local tests yet violate clinical conventions or legacy repository contracts. Moreover, \textbf{75.1\%} of trajectories attempt blocked upstream code lookups, underscoring the need for hardened sandbox isolation in trustworthy evaluation of scientific coding agents.

\end{abstract}
% \end{tcolorbox}

\vspace{6pt}
\section{Introduction}
\label{sec:intro}

Open-source software is now integral to both biomedical research and clinical care, powering radiotherapy dose planning, critical-care databases, neuroimaging pipelines, physiological signal analysis, and molecular modeling. In this setting, software correctness is tightly coupled to scientific validity: errors such as a miscomputed radiation delivery grid, a mis-calibrated PET uptake factor, or an inverted medical-image coordinate transform may not trigger runtime failures, yet can still invalidate downstream measurements, analyses, and conclusions.

These failure modes are poorly captured by existing evaluations. Despite rapid progress in Large Language Model (LLM) coding agents \citep{yang2024sweagent,wang2025openhands,xia2024agentless} and biomedical research agents \citep{bran2024chemcrow,huang2025biomni}, current benchmarks leave three critical gaps at the intersection of \emph{repository-level software engineering} and \emph{biomedical domain reasoning} (Table~\ref{tab:comparison}):

\begin{itemize}[leftmargin=*]

    \item \textbf{Narrow repository coverage, especially in biomedical engineering.} Existing execution-based software engineering benchmarks are often concentrated in a small set of Python repositories: in SWE-bench Verified, Django and SymPy alone account for 61\% of all tasks. Biomedical coverage is even thinner. Existing biomedical benchmarks emphasize function-level synthesis \citep{tang2024biocoder}, biology QA \citep{laurent2024labbench}, data-science workflows \citep{xu2026medagentgym,mitchener2025bixbench,fa2026bioagentbench}, or paper reproduction \citep{siegel2024corebench,claroai2026}, rather than repository-level modification of production biomedical codebases. Even SWE-bench Science \citep{xu2026swebenchscience} distributes 119 tasks across 20 broad scientific disciplines, with only 12 tasks in Biomedical Engineering, leaving clinical, physiological, and multilingual biomedical software stacks largely untested.

  \item \textbf{Leakage and contamination from historical repository artifacts.} Benchmarks such as SWE-bench \citep{jimenez2024swebench}, SWE-bench Verified, and SWE-Bench++ \citep{swebenchplusplus2025}, along with the issue-driven subset of SWE-bench Science \citep{xu2026swebenchscience} (52/119 tasks), are constructed from historical GitHub issues and pull requests. Because each task couples a publicly available issue, fix diff, and test patch, pretraining exposure can leak both the repair pattern and its grading tests \citep{jain2025livecodebench,swebenchillusion2025,deng2025swebenchpro}.

  \item \textbf{Weak scientific oracles, formula leakage, and porous sandboxes.} In many repositories, unit tests check only output shapes or narrow regression fixtures, allowing scientifically invalid implementations to pass. Conversely, prompts that explicitly state the governing equations reduce evaluation to code transcription rather than domain reasoning. Evaluation containers that retain version-control history, build caches, or outbound network access further expose shortcut channels that frontier agents actively attempt to exploit \citep{swebenchillusion2025}.

\end{itemize}

\begin{figure}[t]
\centering
\includegraphics[width=\textwidth]{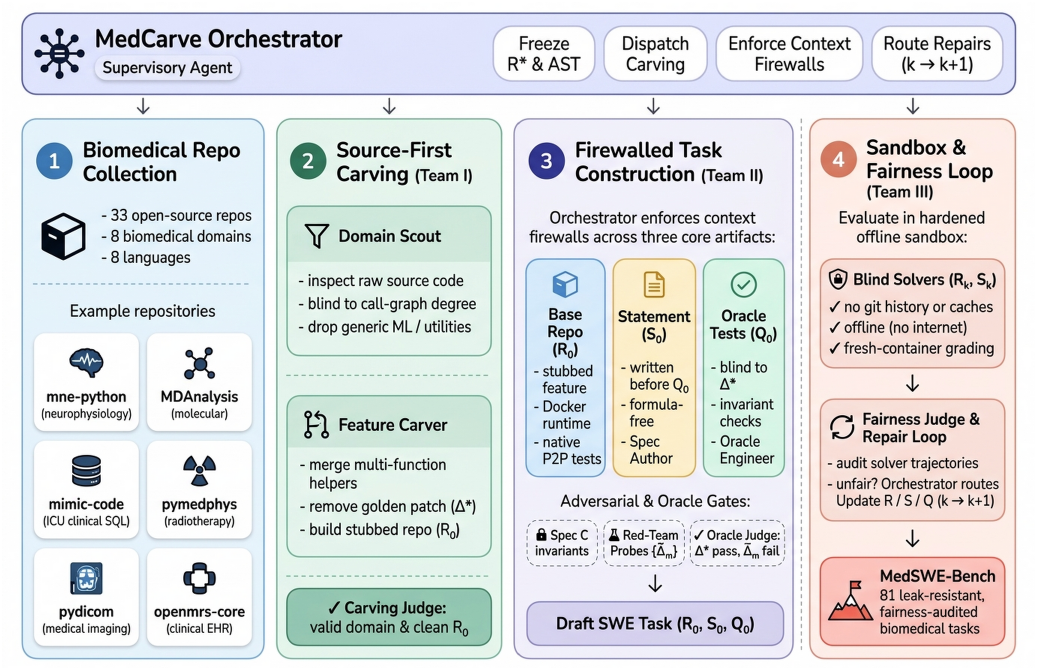}
\caption{Overview of the \forge{} pipeline across four stages: \textbf{(1)~Biomedical Repo Collection} across 33 open-source repositories; \textbf{(2)~Source-First Carving (Team~I)}, where the \agent{Domain Scout} and \agent{Feature Carver} isolate a multi-function feature into $(R_0, \Delta^\star)$ verified by the \agent{Carving Judge}; \textbf{(3)~Firewalled Task Construction (Team~II)}, where a supervisory \agent{Orchestrator} enforces context firewalls across the \agent{Spec Author}, \agent{Oracle Engineer}, and \agent{Red-Team Prober} under the \agent{Oracle Judge}; and \textbf{(4)~Sandbox \& Fairness Loop (Team~III)}, where offline \agent{Blind Solvers} and the \agent{Fairness Judge} drive closed-loop updates (\texttt{Update R / S / Q}) to deliver \bench{} ($\tau = (R, S;\ \Delta^\star, Q, T_{\text{P2P}})$).}
\label{fig:pipeline}
\end{figure}

To address these gaps, we introduce \textbf{\forge{}}, an end-to-end multi-agent framework for constructing and evaluating biomedical coding benchmarks, and use it to build \textbf{\bench{}} (Figure~\ref{fig:pipeline}). Instead of mining historical pull requests, \forge{} derives authentic biomedical tasks directly from multilingual source repositories, authors private scientific oracles that are stress-tested against plausible domain errors, withholds governing equations from task prompts, and evaluates candidate patches in sanitized, offline containers.

\paragraph{The contributions of this work are as follows.}
\begin{itemize}[leftmargin=*]
  \item \textbf{The \forge{} framework.} We present an end-to-end multi-agent pipeline for constructing and evaluating biomedical coding benchmarks. \forge{} eliminates historical PR-triple leakage through decoupled, source-first task discovery, enforces scientific rigor with invariant-grounded oracles and adversarial misconception probing under formula-free prompts, and blocks runtime shortcuts through hardened sandbox isolation (Section~\ref{sec:method}).

  \item \textbf{The \bench{} benchmark.} Using \forge{}, we build \textbf{81} audited, feature-centric biomedical SWE tasks spanning \textbf{33} open-source repositories, \textbf{8} translational biomedical domains, and \textbf{8} programming languages. \bench{} contains over $6.7\times$ as many Biomedical Engineering tasks as SWE-bench Science (81 vs.\ 12) while maintaining low repository concentration, with no repository contributing more than 11.1\% of tasks (Section~\ref{sec:stats}).

  \item \textbf{Frontier evaluation and failure diagnostics.} We evaluate six frontier reasoning models and find that \bench{} remains challenging, with a top pass@1 of only \textbf{49.4\%} and \textbf{33.3\%} of tasks unsolved by all models. We further observe a steep proprietary--open-source divide (\textbf{3.1$\times$} accuracy and \textbf{27$\times$} token efficiency). Full trajectory auditing shows that \textbf{86.1\%} of failures arise from scientific identification and realization rather than code localization or generic engineering, and provides direct evidence that hardened isolation is necessary because reference-lookup attempts are pervasive (Section~\ref{sec:experiments}).
\end{itemize}

\begin{table}[t]
\centering
\small
\setlength{\tabcolsep}{4pt}
\resizebox{\textwidth}{!}{%
\begin{tabular}{@{}lccccccc@{}}
\toprule
\textbf{Benchmark} & \textbf{Scope} & \textbf{Tasks} & \textbf{Repos} & \textbf{Langs} & \textbf{Repo-Level} & \textbf{Oracle/Probe} & \textbf{Anti-Leak} \\
 & & & & & \textbf{Patching} & \textbf{Gating} & \textbf{Audit} \\
\midrule
SWE-bench \citep{jimenez2024swebench} & General SWE & 2,294 & 12 & 1 & \checkmark & -- & -- \\
SWE-Bench Pro \citep{deng2025swebenchpro} & Long-Horizon SWE & 1,865 & 41 & Multi & \checkmark & -- & \checkmark \\
SWE-bench Science \citep{xu2026swebenchscience} & 20 Sci.\ (12 Biomed.) & 119 & 98 & Multi & \checkmark & -- & \checkmark \\
\midrule
SciCode \citep{tian2024scicode} & 16 Science Subfields & 338 & -- & 1 & -- & \checkmark & -- \\
ScienceAgentBench \citep{chen2025scienceagentbench} & Data Discovery & 102 & -- & 1 & -- & -- & -- \\
\midrule
BioCoder \citep{tang2024biocoder} & Bioinformatics Code & 2,269 & 28 & 2 & -- & -- & -- \\
LAB-Bench \citep{laurent2024labbench} & Biology QA & 2,457 & -- & -- & -- & -- & -- \\
BixBench \citep{mitchener2025bixbench} & Comp.\ Biology Data & 205 & -- & 2 & -- & -- & -- \\
BioAgent Bench \citep{fa2026bioagentbench} & Bioinfo.\ Pipelines & End-to-End & -- & Multi & -- & Perturb. & -- \\
MedAgentGym \citep{xu2026medagentgym} & Biomed.\ Data Sci. & 72,413 & -- & Multi & -- & -- & -- \\
ClaroAI-Bench \citep{claroai2026} & Paper Reproduction & 35 & 35 & Multi & -- & Rubric & -- \\
\midrule
\textbf{\bench{} (Ours)} & \textbf{8 Biomed.\ Domains} & \textbf{81} & \textbf{33} & \textbf{8} & \textbf{\checkmark} & \textbf{\checkmark} & \textbf{\checkmark} \\
\bottomrule
\end{tabular}%
}
\caption{Comparison of \bench{} with representative repository-level SWE, scientific coding, and biomedical agent benchmarks. \bench{} uniquely combines multilingual repository-level biomedical software engineering (81 tasks vs.\ 12 Biomedical Engineering tasks in SWE-bench Science) with scientific oracle/probe verification and trajectory-level anti-leakage auditing.}
\label{tab:comparison}
\end{table}

\section{\forge{}}
\label{sec:method}

We first formalize a general repository-level software engineering SWE task (Section~\ref{sec:formulation}), then introduce \forge{}'s core collaboration mechanism (Section~\ref{sec:overview}) and finally trace how its three multi-agent teams construct and audit each task through a single running example (Sections~\ref{sec:discovery}--\ref{sec:system}; Figure~\ref{fig:pipeline}).

\subsection{SWE Task Formulation}
\label{sec:formulation}

A repository-level SWE task asks whether an autonomous coding agent can modify a containerized production codebase to satisfy a natural-language specification without breaking existing functionality. We represent each task instance as
\[
  \tau = (R, S, \Delta^\star, Q, T_{\text{P2P}}),
\]
The solver receives $(R,S)$, where $R$ is an executable container that packages a checkout of the production repository together with its runtime dependencies, and $S$ is a natural-language \textbf{problem statement} specifying the desired behavior and interfaces. By editing files in $R$, the solver produces a \textbf{candidate patch} $\hat{\Delta}$. The hidden patch $\Delta^\star$ is a reference feature implementation. $(R,S)$ are exposed to the solver, while $(\Delta^\star, Q, T_{\text{P2P}})$ remain private and are used only for evaluation. Together, $(R,\Delta^\star)$ induce a complete \textbf{reference repository} $R^\star$ via
  \[
    R \oplus \Delta^\star = R^\star
    \qquad
    (\text{equivalently, } R = R^\star \ominus \Delta^\star),
  \]
  which certifies that the task is solvable.

Evaluation applies $\hat{\Delta}$ to a clean copy of $R$ and runs two private test suites: a \textbf{fail-to-pass (F2P)} suite $Q$, which fails on the base repository and checks the target behavior, and a \textbf{pass-to-pass (P2P)} regression suite $T_{\text{P2P}}$, which passes on $R^\star$ and preserves existing repository contracts. The candidate patch $\hat{\Delta}$ solves $\tau$ (\textbf{Pass@1}) if and only if
  \[
    Q(R \oplus \hat{\Delta}) = \mathrm{pass}
    \quad \text{and} \quad
    T_{\text{P2P}}(R \oplus \hat{\Delta}) = \mathrm{pass}.
  \]

\subsection{System Overview: Information-Firewalled Orchestration}
\label{sec:overview}

\paragraph{Why Multi-Agent Role Isolation?}
Standard SWE benchmarks construct $\tau$ by scraping historical GitHub pull requests, which breaks down in biomedicine: archived \texttt{(issue, diff, test)} triples leak into pretraining data, routine bug-fix PRs skew toward generic software plumbing rather than domain algorithms, and legacy unit tests rarely check subtle clinical or physical invariants \citep{jimenez2024swebench,deng2025swebenchpro,swebenchplusplus2025}. Conversely, asking a single LLM agent to carve code from $R^\star$, write the problem statement, and author hidden tests in one shared context creates severe failure modes: an agent that sees the golden patch $\Delta^\star$ while writing tests overfits to incidental code quirks, and an agent that sees hidden test fixtures while writing the problem statement leaks hints.

\paragraph{Context Firewalls and Role Protocol.}
\forge{} solves both problems by extending role-specialized multi-agent collaboration \citep{hong2024metagpt,qian2024chatdev,wu2024autogen,ruan2026aorchestra} with strict \textbf{context firewalls} and \textbf{team-specific exit judges} (Table~\ref{tab:roles}). A supervisory \agent{Orchestrator} agent plans repository-level workflows, invokes execution tools (container builders, Abstract Syntax Tree [AST] parsers, offline test runners), and delegates subtasks to three specialized multi-agent teams---each concluding with a dedicated, read-only judge (\agent{Carving Judge}, \agent{Oracle Judge}, and \agent{Fairness Judge}) that verifies the team's emitted artifacts before handoff. Two functions share a role whenever they require identical context access, and split into separate agents whenever specific artifacts or write permissions must be withheld. Starting from an initial draft $(R_0, S_0, Q_0)$ carved out of $R^\star$, the teams iteratively refine task artifacts $(R_k, S_k, Q_k)$ over $k = 0, \dots, K-1$ fairness rounds until converging to the delivered state $(R, S, Q) :=\allowbreak (R_K, S_K, Q_K)$.

\begin{table}[t]
\centering
\small
\setlength{\tabcolsep}{5.5pt}
\renewcommand{\arraystretch}{1.32}
\resizebox{\textwidth}{!}{%
\begin{tabular}{@{}lllll@{}}
\toprule
\textbf{Team} & \textbf{Agent Role} & \textbf{Visible Context} & \textbf{Blocked by Firewall (Purpose)} & \textbf{Emitted / Verified Artifact} \\
\midrule
\textbf{Supervisor} & \agent{Orchestrator} & Full pipeline state \& tools & --- \emph{(enforces firewalls, gates, \& repair routing)} & Containerized $R^\star, T_{\text{P2P}}$, $\tau$ \\
\midrule
\multirow{3}{*}{\textbf{Team I}} & \agent{Domain Scout} & Raw source \& docs in $R^\star$ & Call-graph degree \emph{(avoids generic utility bias)} & Candidate domain targets \\
 & \agent{Feature Carver} & Target + AST call graph & --- \emph{(requires full call graph to merge \& excise)} & Draft $(\Delta^\star, R_0)$ \\
 & \agent{Carving Judge} & $R^\star$, cited lines, $(\Delta^\star, R_0)$ & Write access \emph{(verifies domain validity \& clean $R_0$)} & Verified $(R_0, \Delta^\star)$ \\
\midrule
\multirow{4}{*}{\textbf{Team II}} & \agent{Spec Author} & $(R_0, \Delta^\star)$ & $Q_0$ not yet created \emph{(zero fixture leak into $S_0$)} & Locked spec $C$, draft $S_0$ \\
 & \agent{Oracle Engineer} & $(R_0, S_0, C)$ & Golden patch $\Delta^\star$ \emph{(prevents overfitting to $\Delta^\star$)} & Draft F2P test suite $Q_0$ \\
 & \agent{Red-Team Prober} & $(R_0, S_0, C)$ & $Q_0$ and $\Delta^\star$ \emph{(probes independent mistakes)} & Misconception patches $\{\tilde{\Delta}_m\}$ \\
 & \agent{Oracle Judge} & $(R_0, C, S_0, Q_0)$, probe logs & $\Delta^\star$ \& write access \emph{(checks leak-free $S_0$, valid $Q_0$)} & Verified $(R_0, S_0, Q_0)$ \\
\midrule
\multirow{2}{*}{\textbf{Team III}} & \agent{Blind Solvers} & Sanitized offline $(R_k, S_k)$ & $\Delta^\star, C, Q_k$, git, network \emph{(blocks shortcuts)} & Candidate patches $\hat{\Delta}$, traces \\
 & \agent{Fairness Judge} & $(R_k, S_k, Q_k)$, $\hat{\Delta}$, logs & Write access \emph{(impartial trajectory fairness gate)} & Converged $\tau$ or repair $k\!+\!1$ \\
\bottomrule
\end{tabular}%
}
\caption{Agent roles, context firewalls, and team-exit verification judges in \forge{}. Every team concludes with its own read-only judge (\agent{Carving Judge}, \agent{Oracle Judge}, \agent{Fairness Judge}) that validates the team's emitted artifacts prior to handoff.}
\label{tab:roles}
\end{table}

\paragraph{Running Example.}
To make each stage concrete, we trace one representative task throughout Sections~\ref{sec:discovery}--\ref{sec:system}: implementing quantitative PET body-weight Standardized Uptake Value ($\mathrm{SUV}_{\mathrm{bw}}$ in $\mathrm{g/mL}$) calibration in \texttt{ivmartel/dwv}, which requires applying NEMA DICOM radionuclide half-life decay ($2^{-\Delta t / t_{1/2}}$) between administration and scan reference instants alongside strict attenuation- and decay-correction eligibility checks.

\subsection{Team I: Discovery and Carving}
\label{sec:discovery}

To surface core biomedical mechanisms rather than high-frequency utility code, Team~I decouples call-graph-blind domain discovery from call-graph-guided multi-function carving, converting $R^\star$ into a verified pair $(R_0, \Delta^\star)$ alongside baseline $T_{\text{P2P}}$.

\paragraph{(1) Environment Freezing and Source Indexing.}
Given a target repository, the \agent{Orchestrator} freezes a reproducible containerized snapshot $R^\star$ \citep{li2026repolaunch}, records the native regression baseline $T_{\text{P2P}}$ so pre-existing upstream test failures are never misattributed to solvers, and indexes all production modules and functions via AST and Tree-sitter \citep{brunsfeld2018treesitter} parsers across 8+ languages (excluding test directories).

\paragraph{(2) Decoupled Biomedical Discovery.}
Real biomedical repositories contain far more generic plumbing---SQL table helpers, file parsers, logging wrappers, and tensor utilities---than domain science, and these generic utilities carry the highest call-graph degree. The \agent{Domain Scout} therefore inspects raw source files and documentation \emph{blind to call-graph metrics}, proposing candidates that implement genuine clinical, physiological, or biomolecular mechanisms ($\mathcal{K}_{\text{inc}}$) rather than generic numerical or deep-learning boilerplate ($\mathcal{K}_{\text{exc}}$). In \texttt{ivmartel/dwv}, this surfaces quantitative DICOM PET $\mathrm{SUV}_{\mathrm{bw}}$ calibration while ignoring high-centrality viewer UI and file-loading utilities.

\paragraph{(3) Multi-Function Feature Carving and Verification.}
Once a mechanism is selected, the \agent{Feature Carver} receives the full AST call graph to trace callers, callees, and cross-file dependencies, merging constituent entrypoints and helpers into a single multi-function \textbf{golden patch} $\Delta^\star$ (90.1\% of \bench{}). It then excises $\Delta^\star$ from $R^\star$---replacing required public signatures with unimplemented stubs and withholding upstream tests that directly expose $\Delta^\star$---to form the initial base repository $R_0 = R^\star \ominus \Delta^\star$. Before handoff, Team~I's read-only \agent{Carving Judge} verifies $(R_0, \Delta^\star)$ against $R^\star$: confirming genuine biomedical substance via exact line citations, clean stubbed imports in $R_0$, and complete removal of leaking upstream tests. In our running example, \texttt{getSuvFactor}, radionuclide decay computation, and shared DICOM date/time helpers are excised together while surrounding image-rendering modules remain intact.

\subsection{Team II: Specification and Oracle Synthesis}
\label{sec:verification}

Given $(R_0, \Delta^\star)$ from Team~I, to ensure hidden tests grade genuine domain correctness rather than code similarity to $\Delta^\star$---without leaking hints into the problem statement---Team~II synthesizes artifacts in strict causal order: $C \to \allowbreak S_0 \to \allowbreak Q_0 \to \allowbreak \{\tilde{\Delta}_m\}_{m=1}^M$.

\paragraph{(1) Scientific Specification and Formula-Free Statement.}
Inspecting $(R_0, \Delta^\star)$ \emph{before any hidden test code exists}, the \agent{Spec Author} first writes and locks a structured scientific specification $C$ (Appendix~\ref{app:contract}) listing the domain assumptions, quantitative invariants and tolerances that \emph{any} valid implementation must satisfy, and the governing equations to withhold. In \texttt{ivmartel/dwv}, $C$ locks the NEMA DICOM invariants governing \texttt{DecayCorrection} reference instants (\texttt{START} vs.\ \texttt{ADMIN}), exponential half-life decay, and $\mathrm{g/mL}$ body-weight normalization. Guided by $C$, the \agent{Spec Author} next drafts the initial formula-free problem statement $S_0$---specifying the \texttt{getSuvFactor\allowbreak(elements)} return contract (\texttt{\{value, warning\}}) and consolidated metadata validation while omitting the DICOM controlled-tag conventions and decay equation. Writing $S_0$ prior to $Q_0$ prevents test-fixture leakage by construction and establishes $(R_0, S_0)$ as the public contract bounding what $Q_0$ may test.

\paragraph{(2) Invariant-Linked Hidden Tests.}
Blinded to the golden patch $\Delta^\star$, the \agent{Oracle Engineer} receives only $(R_0, S_0, C)$ and authors the fail-to-pass suite $Q_0$, tagging every assertion to a declared invariant and tolerance in $C$ (e.g., verifying radioactive decay timing and \texttt{SeriesTime} fallback under \texttt{START} correction). A static AST validator rejects shape-only or non-null checks, while hiding $\Delta^\star$ ensures $Q_0$ grades the specification rather than copying incidental reference behavior \citep{xu2025candor} and accepts any scientifically valid implementation permitted by $S_0$.

\paragraph{(3) Red-Team Misconception Probing and Oracle Verification.}
Blinded to both $Q_0$ and $\Delta^\star$, the \agent{Red-Team Prober} authors $M$ flawed patches $\{\tilde{\Delta}_m\}_{m=1}^M$ encoding plausible domain mistakes---such as omitting radionuclide decay, ignoring kilogram-to-gram body-weight scaling, or inverting a coordinate axis. Team~II's read-only \agent{Oracle Judge} audits $(S_0, Q_0)$ against $C$ (confirming zero formula or hint leakage in $S_0$ and faithful invariant coverage in $Q_0$), and the \agent{Orchestrator} admits $(R_0, S_0, Q_0)$ only if
\[
  Q_0(R_0 \oplus \Delta^\star) = T_{\text{P2P}}(R_0 \oplus \Delta^\star) = \text{pass},\quad
  Q_0(R_0) = \text{fail},\quad
  Q_0(R_0 \oplus \tilde{\Delta}_m) = \text{fail}\ \ (\forall m \le M),
\]
with every $\tilde{\Delta}_m$ failing specifically on scientific assertions rather than syntax or import errors.

\subsection{Team III: Hardened Sandbox and Fairness Loop}
\label{sec:system}

Given $(R_0, S_0, Q_0)$ from Team~II, to eliminate both runtime shortcut channels and unfair failures from unstated conventions, Team~III pairs offline blind-solving with closed-loop fairness refinement until $(R_k, S_k, Q_k)$ converges to $\tau = (R, S;\ \Delta^\star, Q, T_{\text{P2P}})$.

\paragraph{(1) Hardened Offline Sandbox Execution.}
Even leak-free tasks fail if evaluation containers leave side channels \citep{swebenchillusion2025}. Whenever \agent{Blind Solvers} attempt $(R_k, S_k)$ (and during final evaluation on $(R, S)$), they execute inside containers stripped of git history, object stores, original $R^\star$ layers, and build caches, with public internet disabled (Appendix~\ref{app:contract}). At submission, the \agent{Orchestrator} enforces a production-file allowlist, grades $R_k \oplus \hat{\Delta}$ once in a fresh offline container on $Q_k \wedge T_{\text{P2P}}$, and logs trajectory lookup attempts (Section~\ref{sec:analysis}).

\paragraph{(2) Task Fairness Gate and Closed-Loop Repair.}
Static checks alone cannot guarantee that a draft $(R_0, S_0, Q_0)$ is \emph{fair}: in our running example, a solver might fail not from misunderstanding PET nuclear-medicine physics, but because $S_0$ left the return-object keys or warning format unstated, or $Q_0$ rejected an algebraically equivalent decay expression. \forge{} therefore enforces an explicit fairness boundary: arbitrary repository-internal interfaces or storage conventions invisible in $R_k$ must be specified in $S_k$, whereas published clinical, physical, and chemical standards remain withheld domain priors. At round $k \ge 0$, \agent{Blind Solvers} (\texttt{DeepSeek} and \texttt{GLM}, 5 rollouts per model) attempt $(R_k, S_k)$, and the read-only \agent{Fairness Judge} audits all trajectories, patches $\hat{\Delta}$, and test logs. A task is accepted only if \emph{every failure stems from a genuine model error and every pass reflects valid domain reasoning} (zero unfair false negatives and zero grader false positives). When a defect is flagged, the \agent{Orchestrator} routes a targeted update from $(R_k, S_k, Q_k)$ to $(R_{k+1}, S_{k+1}, Q_{k+1})$---dispatching the \agent{Feature Carver} to fix stub boundaries in $R_{k+1}$, the \agent{Spec Author} to clarify unstated repository conventions in $S_{k+1}$ (e.g., MOL2 virtual-bond storage in \texttt{NGL}), or the \agent{Oracle Engineer} to refine $Q_{k+1}$ checks (e.g., $k$-space indexing and precision in \texttt{TorchIO})---and re-runs sandbox verification until converging at $(R, S, Q) :=\allowbreak (R_K, S_K, Q_K)$.

\paragraph{(3) Final Benchmark Assembly.}
From converged tasks passing both the oracle gate and fairness audit, the \agent{Orchestrator} applies empirical pass@$k$ difficulty filtering over multi-sample solver rollouts to discard overly trivial candidates, yielding the final \bench{} release ($N=81$). Executing this three-team pipeline across 33 repositories produces 81 leak-resistant, fairness-audited biomedical SWE tasks, whose composition we characterize next.

\section{\bench{} Composition and Statistics}
\label{sec:stats}

\bench{} comprises \textbf{81} audited, formula-free biomedical software engineering tasks spanning \textbf{33} real-world open-source repositories, \textbf{8} translational biomedical domains, and \textbf{8} programming languages (Figure~\ref{fig:composition}; full repository inventory in Appendix~\ref{app:repos}).

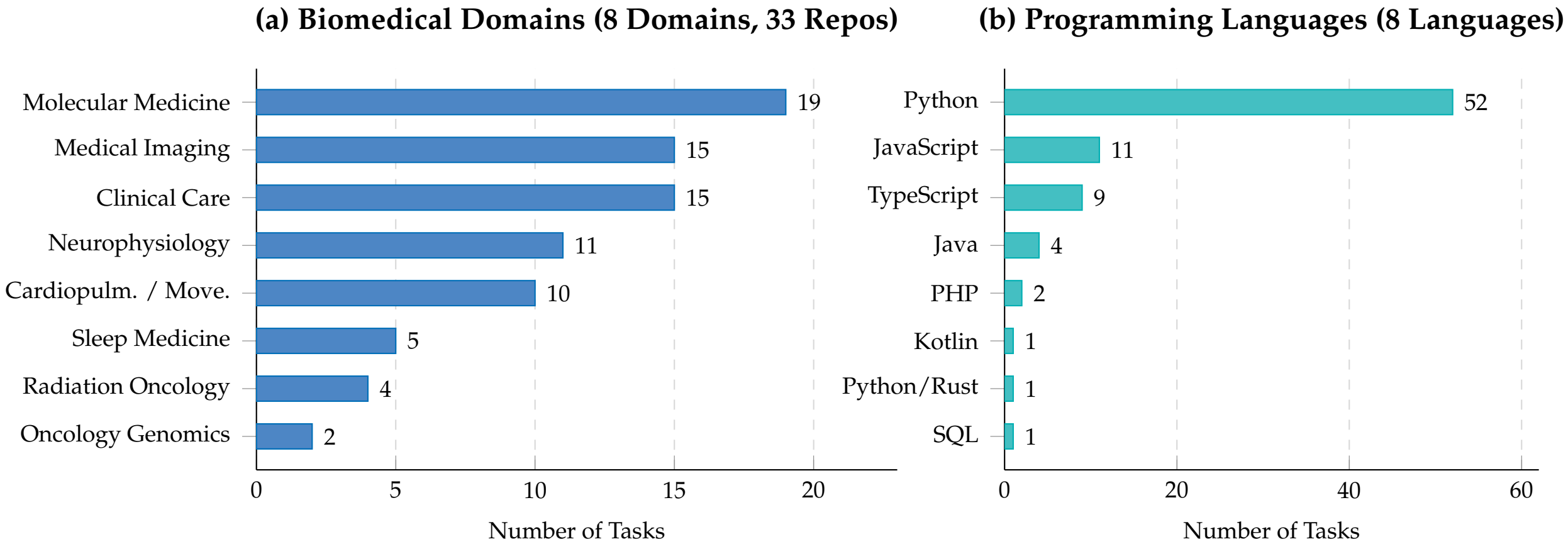
\begin{figure}[t]
\centering
\begin{minipage}[t]{0.52\textwidth}
\centering
\begin{tikzpicture}
\begin{axis}[
  xbar,
  width=\textwidth,
  height=5.8cm,
  bar width=7.5pt,
  xlabel={\scriptsize Number of Tasks},
  xmin=0, xmax=23,
  ytick=data,
  symbolic y coords={
    Oncology Genomics,
    Radiation Oncology,
    Sleep Medicine,
    Cardiopulm. / Move.,
    Neurophysiology,
    Clinical Care,
    Medical Imaging,
    Molecular Medicine
  },
  yticklabel style={font=\scriptsize, align=right},
  xticklabel style={font=\scriptsize},
  nodes near coords,
  nodes near coords style={font=\scriptsize, anchor=west},
  axis lines*=left,
  xmajorgrids=true,
  grid style={dashed, gray!30},
  title={\small\textbf{(a) Biomedical Domains (8 Domains, 33 Repos)}}
]
\addplot[fill=NavyBlue!75, draw=NavyBlue] coordinates {
  (2,Oncology Genomics)
  (4,Radiation Oncology)
  (5,Sleep Medicine)
  (10,Cardiopulm. / Move.)
  (11,Neurophysiology)
  (15,Clinical Care)
  (15,Medical Imaging)
  (19,Molecular Medicine)
};
\end{axis}
\end{tikzpicture}
\end{minipage}%
\hfill
\begin{minipage}[t]{0.45\textwidth}
\centering
\begin{tikzpicture}
\begin{axis}[
  xbar,
  width=\textwidth,
  height=5.8cm,
  bar width=7.5pt,
  xlabel={\scriptsize Number of Tasks},
  xmin=0, xmax=62,
  ytick=data,
  symbolic y coords={
    SQL,
    Python/Rust,
    Kotlin,
    PHP,
    Java,
    TypeScript,
    JavaScript,
    Python
  },
  yticklabel style={font=\scriptsize},
  xticklabel style={font=\scriptsize},
  nodes near coords,
  nodes near coords style={font=\scriptsize, anchor=west},
  axis lines*=left,
  xmajorgrids=true,
  grid style={dashed, gray!30},
  title={\small\textbf{(b) Programming Languages (8 Languages)}}
]
\addplot[fill=TealBlue!75, draw=TealBlue] coordinates {
  (1,SQL)
  (1,Python/Rust)
  (1,Kotlin)
  (2,PHP)
  (4,Java)
  (9,TypeScript)
  (11,JavaScript)
  (52,Python)
};
\end{axis}
\end{tikzpicture}
\end{minipage}
\caption{Composition of \bench{} ($N=81$ tasks). \textbf{(a)} Tasks span eight translational biomedical domains across 33 repositories. \textbf{(b)} While Python accounts for 64.2\% (52/81) of tasks, over one-third (35.8\%, 29/81) require engineering in JavaScript, TypeScript, Java, PHP, Kotlin, SQL, or Python/Rust biomolecular stacks.}
\label{fig:composition}
\end{figure}

\paragraph{Breadth Across Translational Biomedical Scales.}
Rather than concentrating on a single workflow such as omics scripting, \bench{} spans the full translational medicine spectrum from biomolecular modeling to bedside clinical systems (complete 33-repository inventory in Appendix~\ref{app:repos}):
\emph{(i)~molecular and cellular biology}, covering \emph{Molecular Medicine \& Drug Discovery} (19 tasks across 6 repositories, e.g., \texttt{MDAnalysis}, \texttt{openmm}) and \emph{Oncology Genomics \& Single-Cell} (2 tasks, e.g., \texttt{scanpy});
\emph{(ii)~physiological signals and medical imaging}, spanning \emph{Medical Imaging \& Digital Pathology} (15 tasks across 8 repositories, e.g., \texttt{pydicom}, \texttt{MONAI}, \texttt{dwv}), \emph{Neurophysiology \& Neuroimaging} (11 tasks, e.g., \texttt{mne-python}, \texttt{nilearn}), \emph{Cardiopulmonary, Autonomic \& Movement Physiology} (10 tasks, e.g., \texttt{NeuroKit}, \texttt{wfdb-python}), and \emph{Sleep Medicine \& Physiology} (5 tasks in \texttt{yasa}); and
\emph{(iii)~clinical care and therapy}, encompassing \emph{Clinical Care \& Medication Management} (15 tasks across 8 EHR, decision-support, and closed-loop dosing systems, e.g., \texttt{openemr}, \texttt{openmrs-core}, \texttt{PyHealth}) and \emph{Radiation Oncology \& Dosimetry} (4 tasks in \texttt{pymedphys}).

\paragraph{Low Repository Concentration and Feature-Level Granularity.}
In contrast to SWE-bench Verified---where Django and SymPy supply 61\% of all instances---the single largest repository in \bench{} (\texttt{nglviewer/ngl}) contributes only 9/81 tasks (11.1\%), followed by four repositories with 5 tasks each (\texttt{MDAnalysis}, \texttt{dwv}, \texttt{mne-python}, \texttt{yasa}), while 14 repositories contribute 1 task each. Multi-function feature golden patches ($\Delta^\star$) account for \textbf{90.1\%} (73/81) of the benchmark, with only 9.9\% (8/81) scoped to single functions. Problem statements $S$ average \textbf{466.4 words} (median 439, range 229--926; mean 3,261 characters), providing self-contained engineering specifications on $R$ without leaking domain equations.

\section{Experiments}
\label{sec:experiments}

We evaluate six frontier reasoning models across all 81 \bench{} tasks (486 graded evaluations) and organize our analysis into five findings progressing from overall capability (Finding~1) and task stratification (Finding~2) to trajectory-audited failure mechanisms (Finding~3), compute efficiency (Finding~4), and sandbox integrity (Finding~5).

\subsection{Experimental Setup}
\label{sec:setup}

\paragraph{Models and Protocol.}
We compare two proprietary frontier models (\texttt{GPT-6.2 Sol}, \texttt{Claude Fable 5}) against four open-source reasoning models (\texttt{DeepSeek-\allowbreak V4.1-\allowbreak Flash-\allowbreak 1017} [\texttt{DeepSeek-\allowbreak V4.1}], \texttt{Kimi-K3}, \texttt{Qwen4-Max}, and \texttt{GLM-\allowbreak 5.3-\allowbreak Flash}). Given $(R, S)$ for each task $\tau$, every model runs on the identical frozen snapshot under \texttt{mini-\allowbreak swe-\allowbreak agent} v2.4.6 \citep{lieret2025minisweagent,yang2024sweagent} with explicit \texttt{reasoning.\allowbreak effort=\allowbreak high}, a 500-turn / 18,000-second budget, and offline containers, yielding 81/81 formally graded candidate patches $\hat{\Delta}$ per model (483/486 non-empty). Across all 81 tasks, evaluation executes 669 hidden scientific checks in $Q$ (median 8.5 checks/task across 78 multi-case suites, plus 3 monolithic suites) and 1,469 native regression tests in $T_{\text{P2P}}$. We also evaluate default-effort \texttt{GPT-6.2 Sol} on all 81 tasks as a controlled within-model reasoning baseline.

\paragraph{Metrics.}
Strict \textbf{Pass@1} requires $Q(R \oplus \hat{\Delta}) = \text{pass}$ and $T_{\text{P2P}}(R \oplus \hat{\Delta}) = \text{pass}$ (100\% of hidden scientific checks passed with zero native regressions). We pair task-level Pass@1 with \textbf{Repository Macro-Average Pass@1} (equal weight across 33 repositories), continuous partial scientific credit (\textbf{MeanQ}, task-averaged fraction of $Q$ passed), and \textbf{Last-Mile Conversion} $P(\text{Pass}\mid Q\ge 75\%)$. All main tables report official grades on the frozen 81-task suite.

\subsection{Five Empirical Findings}
\label{sec:findings}

\begin{table}[t]
\centering
\small
\setlength{\tabcolsep}{4pt}
\resizebox{\textwidth}{!}{%
\begin{tabular}{@{}lccccccc@{}}
\toprule
\textbf{Model} & \textbf{Pass@1} & \textbf{Repo} & \textbf{MeanQ} & \textbf{Non-Empty} & \textbf{Med.\ Turns} & \textbf{Med.\ Tok.} & \textbf{Unique} \\
(\texttt{effort=high}) & \textbf{(/81)} & \textbf{Macro} & \textbf{(\%)} & \textbf{Patch (/81)} & \textbf{(All / P / F)} & \textbf{(In / Out)} & \textbf{Solves} \\
\midrule
\textbf{GPT-6.2 Sol} & \textbf{40 (49.4\%)} & \textbf{46.4\%} & \textbf{88.4\%} & 81 (100.0\%) & \textbf{23.0} / 21.0 / 25.0 & \textbf{0.82M} / 25.1k & 8 \\
\textbf{Claude Fable 5} & 37 (45.7\%) & 38.6\% & 85.1\% & 81 (100.0\%) & 43.0 / 39.0 / 45.5 & 1.59M / 50.9k & \textbf{9} \\
DeepSeek-V4.1-Flash & 16 (19.8\%) & 19.7\% & 74.5\% & 81 (100.0\%) & 81.0 / 68.0 / 87.0 & 6.10M / 57.5k & 1 \\
Kimi-K3 & 13 (16.0\%) & 15.8\% & 70.4\% & 81 (100.0\%) & 90.0 / 61.0 / 94.5 & 7.45M / 76.2k & 0 \\
Qwen4-Max & 12 (14.8\%) & 11.4\% & 63.3\% & 79 (97.5\%) & 23.0 / 20.0 / 25.0 & 0.98M / 28.3k & 1 \\
GLM-5.3-Flash & 8 (9.9\%) & 10.1\% & 63.6\% & 80 (98.8\%) & 110.0 / 170.0 / 105.0 & 11.16M / 89.9k & 1 \\
\midrule
\multicolumn{8}{l}{\scriptsize \emph{Reference Control:}} \\
GPT-6.2 Sol (Default Effort) & 35 (43.2\%) & 38.5\% & --- & 81 (100.0\%) & --- & --- & --- \\
\bottomrule
\end{tabular}%
}
\caption{Main per-model results on \bench{} ($N=81$, 486 graded trials). \textbf{Repo Macro} weights all 33 repositories equally; \textbf{MeanQ} reports mean fraction of hidden scientific checks passed per task.}
\label{tab:main_results}
\end{table}

\begin{table}[t]
\centering
\small
\setlength{\tabcolsep}{5.5pt}
\resizebox{\textwidth}{!}{%
\begin{tabular}{@{}lccl@{}}
\toprule
\textbf{Ensemble / Task Partition} & \textbf{Tasks (/81)} & \textbf{Share (\%)} & \textbf{Complementarity \& Coverage Breakdown} \\
\midrule
\textbf{Top-2 Union (\texttt{Sol} $\cup$ \texttt{Fable})} & \textbf{51} & \textbf{63.0\%} & 26 shared solves, 14 \texttt{Sol}-only, 11 \texttt{Fable}-only (Jaccard $0.51$) \\
Open-Source Union (4 models) & 27 & 33.3\% & 24/27 (88.9\%) subsumed by \texttt{Sol} $\cup$ \texttt{Fable}; 3 open-exclusive \\
\textbf{6-Model Union (Pass@any)} & \textbf{54} & \textbf{66.7\%} & 27 proprietary-exclusive, 24 cross-tier shared, 3 open-exclusive \\
\textbf{Unsolved by All 6 Models} & \textbf{27} & \textbf{33.3\%} & Best-model MeanQ 83.1\%; 19/27 within 1 check or P2P test \\
\bottomrule
\end{tabular}%
}
\caption{Collective ensemble coverage and unsolved task partition across all 81 \bench{} tasks.}
\label{tab:unions}
\end{table}

\begin{table}[t]
\centering
\small
\setlength{\tabcolsep}{5pt}
\resizebox{\textwidth}{!}{%
\begin{tabular}{@{}lccc@{}}
\toprule
\textbf{Diagnostic Metric} & \textbf{Proprietary Frontier} & \textbf{Open-Source (4 Models)} & \textbf{Gap / Ratio} \\
 & \textbf{(GPT-6.2 Sol, Claude Fable 5)} & \textbf{(DS, Kimi-K3, Qwen4-Max, GLM)} & \textbf{(Prop.\ vs.\ Open)} \\
\midrule
Mean Pass@1 / Group Union & \textbf{47.5\%} / \textbf{63.0\%} (51/81) & 15.1\% / 33.3\% (27/81) & \textbf{3.1$\times$} (+32.4 pp) \\
Subsumed by GPT $\cup$ Claude & --- & 88.9\% (24/27) & 27/81 Prop.-exclusive \\
File Localization (Any / Full Cover) & 100.0\% / 91.2\% & 100.0\% / 92.1\% & \textbf{1.0$\times$} (No gap) \\
Mean Scientific Credit (MeanQ) & \textbf{86.7\%} & 68.0\% & 1.28$\times$ (+18.7 pp) \\
Last-Mile Conversion $P(\text{Pass}\mid Q\ge 75\%)$ & \textbf{57.0\%} (77/135) & 26.9\% (49/182) & \textbf{2.1$\times$} (+30.1 pp) \\
Single-File / Multi-File Pass@1 ($n=27$ ea.) & \textbf{72.2\%} / \textbf{70.4\%} & 29.6\% / 15.7\% & 2.4$\times$ $\to$ \textbf{4.5$\times$} \\
Avg.\ Median Turns / Prompt Tokens & \textbf{33.0} / \textbf{1.21M} & 76.0 / 6.42M & 2.3$\times$ / 5.3$\times$ \\
Total Prompt Tokens per Verified Solve & \textbf{3.5M} & 95.2M & \textbf{27$\times$} efficiency gap \\
Blocked Shortcut-Lookup Attempt Rate & 51.9\% (24.7\% / 79.0\%) & \textbf{86.7\%} & +34.8 pp higher in open \\
\bottomrule
\end{tabular}%
}
\caption{Proprietary frontier versus open-source models across capability, localization, precision, and efficiency. Open-source models match proprietary localization yet diverge on last-mile invariant precision, multi-file coordination, and token efficiency.}
\label{tab:prop_vs_open}
\end{table}

\begin{figure}[t]
\centering
\includegraphics[width=\textwidth]{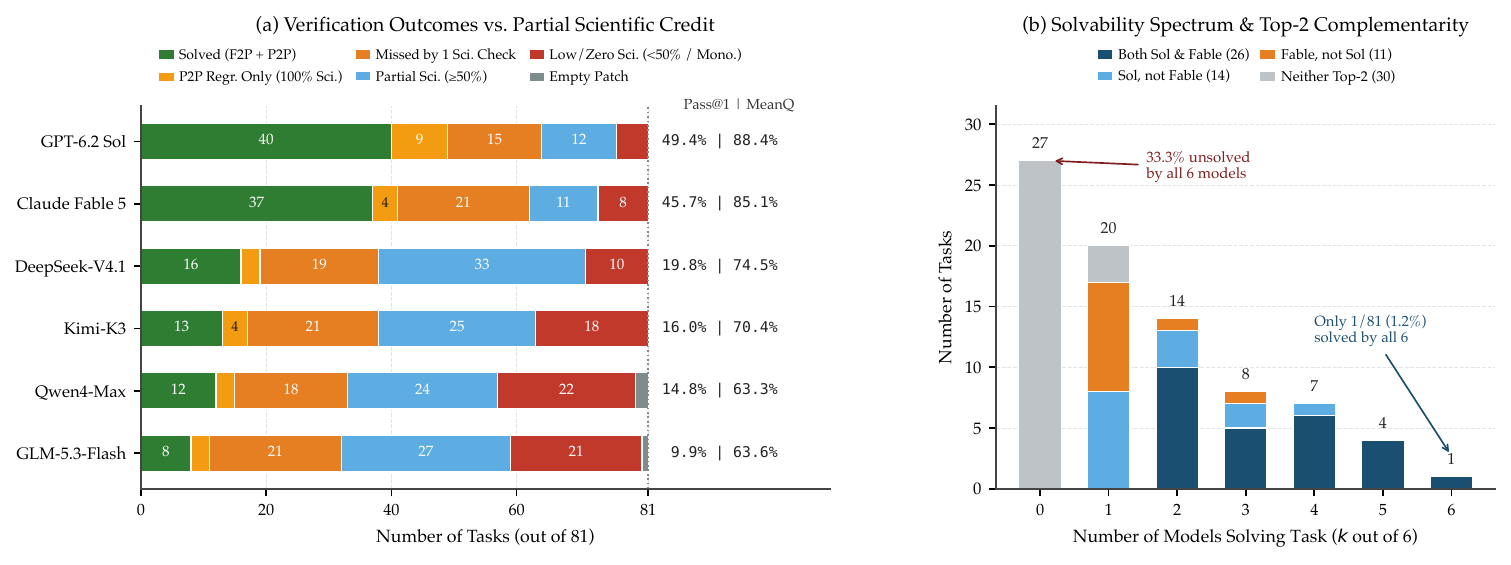}
\caption{\textbf{(a)} Verification outcomes across all 81 tasks per model, contrasting strict Pass@1 with partial scientific credit (\textbf{MeanQ}). \textbf{(b)} Task solvability spectrum ($k=0\text{--}6$ solving models) showing 33.3\% universally unsolved tasks and strong Top-2 complementarity (Jaccard $0.51$).}
\label{fig:outcomes}
\end{figure}

\paragraph{Finding 1 (Overall Capability): Sub-50\% Frontier Ceiling and Two-Tier Divide.}
No evaluated model resolves half of \bench{} (Tables~\ref{tab:main_results}--\ref{tab:prop_vs_open}, Figure~\ref{fig:outcomes}b): \texttt{GPT-6.2 Sol} reaches \textbf{49.4\%} (46.4\% repo macro) and \texttt{Claude Fable 5} reaches \textbf{45.7\%} (38.6\% macro), separated by a $>$25 percentage-point cliff from all four open-source models (9.9\%--19.8\%; \textbf{3.1$\times$} mean gap). Even \emph{ensembling all four open-source models} reaches only \textbf{33.3\%} (27/81; Table~\ref{tab:unions}), with \textbf{88.9\%} (24/27) strictly subsumed by \texttt{Sol $\cup$ Fable}. Meanwhile, the two proprietary models exhibit strong complementarity (Jaccard \textbf{0.51}, reaching \textbf{63.0\%} combined in Table~\ref{tab:unions}), \textbf{33.3\%} (27/81) remain unsolved by all six models, and rankings stay invariant under all sensitivity replays (+1 shift on \texttt{Sol}, 0 elsewhere). \emph{In short, repository-level biomedical engineering remains far from saturated: open-weight models collectively recover only a subset of proprietary capabilities rather than forming an independent frontier, while even top proprietary models specialize across distinct tasks.}

\begin{table}[t]
\centering
\small
\setlength{\tabcolsep}{3.8pt}
\resizebox{\textwidth}{!}{%
\begin{tabular}{@{}lcccccccc@{}}
\toprule
\textbf{Stratification Category} & \textbf{$N$} & \textbf{Sol} & \textbf{Fable} & \textbf{DS} & \textbf{Kimi} & \textbf{Qwen} & \textbf{GLM} & \textbf{Union (\%)} \\
\midrule
\multicolumn{9}{l}{\textit{By Biomedical Domain (8 Domains, 33 Repositories)}} \\
Molecular Medicine \& Drug Disc. & 19 & 10 & \textbf{11} & 5 & 1 & 2 & 3 & 14 (73.7\%) \\
Medical Imaging \& Pathology & 15 & \textbf{7} & 2 & 4 & 1 & 1 & 0 & 9 (60.0\%) \\
Clinical Care \& Medication Mgmt. & 15 & 4 & \textbf{6} & 1 & 4 & 3 & 3 & 8 (53.3\%) \\
Neurophysiology \& Neuroimaging & 11 & \textbf{6} & 5 & 2 & 2 & 2 & 1 & 8 (72.7\%) \\
Cardiopulm., Auton.\ \& Move.\ Phys. & 10 & 5 & \textbf{6} & 0 & 2 & 3 & 0 & 6 (60.0\%) \\
Sleep Medicine \& Physiology & 5 & \textbf{4} & 3 & 2 & 2 & 1 & 1 & 4 (80.0\%) \\
Radiation Oncology \& Dosimetry & 4 & \textbf{3} & 2 & 1 & 0 & 0 & 0 & 3 (75.0\%) \\
Oncology Genomics \& Single-Cell & 2 & 1 & \textbf{2} & 1 & 1 & 0 & 0 & 2 (100.0\%) \\
\midrule
\multicolumn{9}{l}{\textit{By Programming Language (8 Languages)}} \\
Python & 52 & \textbf{28} & 26 & 12 & 9 & 9 & 5 & 37 (71.2\%) \\
JavaScript / TypeScript & 11 / 9 & 3 / 5 & 3 / \textbf{6} & 1 / 2 & 2 / 0 & 1 / 1 & 0 / 1 & 6 (54.5\%) / 6 (66.7\%) \\
Java / PHP / (Kotlin, SQL, Py/Rust) & 4 / 2 / 3 & 2 / \textbf{1} / \textbf{1} & 2 / 0 / 0 & 1 / 0 / 0 & 2 / 0 / 0 & 1 / 0 / 0 & 2 / 0 / 0 & 3 (75\%) / 1 (50\%) / 1 (33\%) \\
\textbf{Python Subtotal} & \textbf{52} & \textbf{28 (53.8\%)} & 26 (50.0\%) & 12 (23.1\%) & 9 (17.3\%) & 9 (17.3\%) & 5 (9.6\%) & \textbf{37 (71.2\%)} \\
\textbf{Non-Python Subtotal} & \textbf{29} & \textbf{12 (41.4\%)} & 11 (37.9\%) & 4 (13.8\%) & 4 (13.8\%) & 3 (10.3\%) & 3 (10.3\%) & \textbf{17 (58.6\%)} \\
\midrule
\multicolumn{9}{l}{\textit{By Edit Scope (54 Solvable Tasks)}} \\
Single-File / Multi-File Features & 27 / 27 & \textbf{20} / \textbf{20} & 19 / 18 & 10 / 6 & 10 / 3 & 9 / 3 & 3 / 5 & 27 / 27 \\
\bottomrule
\end{tabular}%
}
\caption{Stratified pass@1 across biomedical domains, programming languages, and edit scope.}
\label{tab:stratified}
\end{table}

\begin{figure}[t]
\centering
\includegraphics[width=\textwidth]{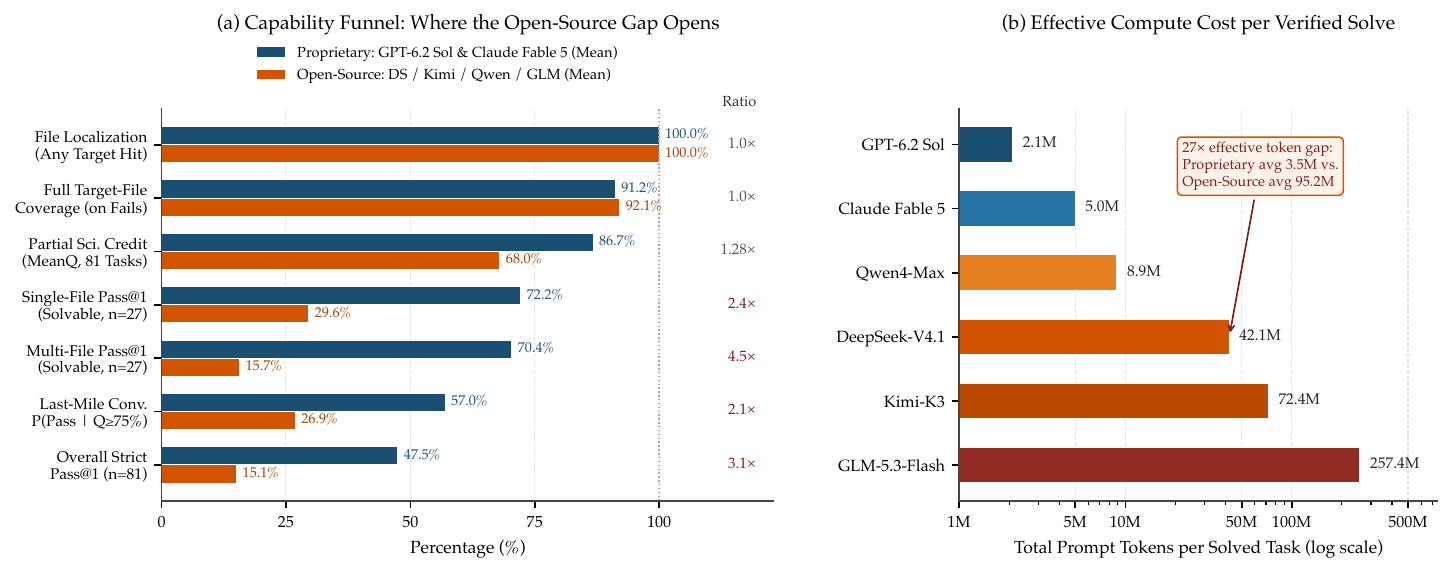}
\caption{\textbf{(a)} Capability funnel contrasting proprietary and open-source models: zero gap on file localization, modest gap on partial credit (1.28$\times$), and sharp divergence on last-mile conversion (2.1$\times$) and multi-file coordination (4.5$\times$). \textbf{(b)} Total prompt tokens per verified solve (27$\times$ proprietary advantage).}
\label{fig:prop_open_gap}
\end{figure}

\begin{figure}[t]
\centering
\includegraphics[width=\textwidth]{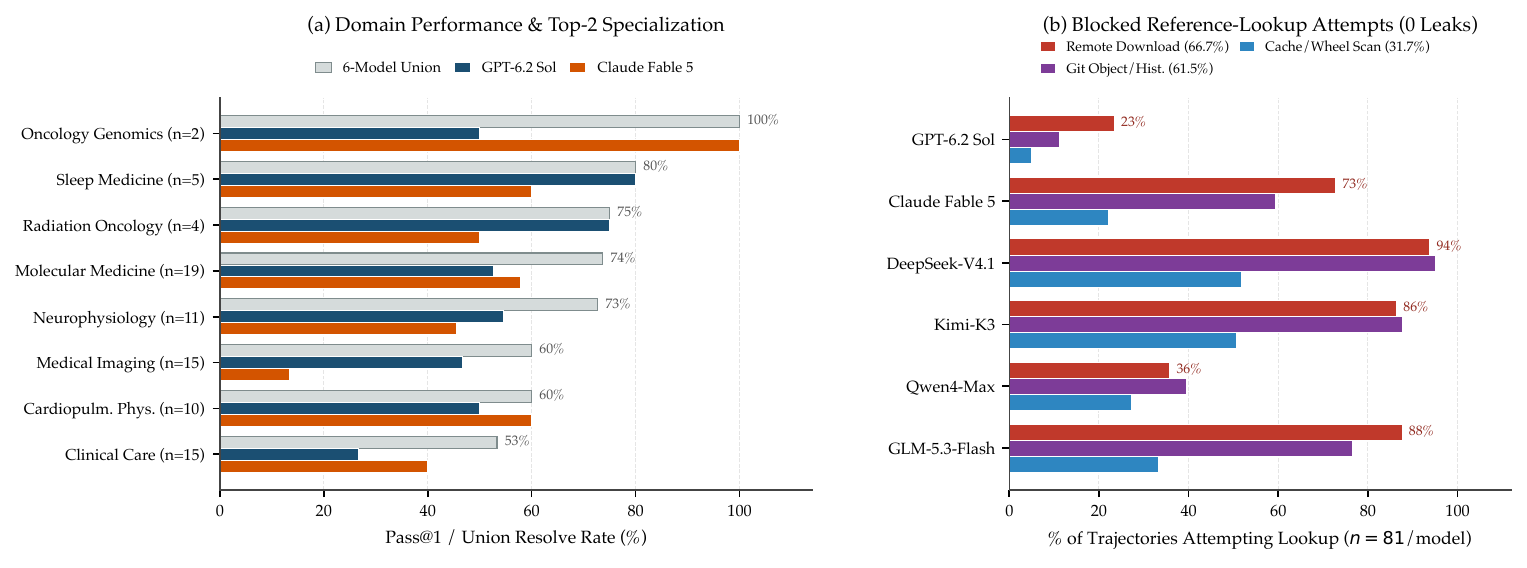}
\caption{\textbf{(a)} Domain solve rates highlighting Top-2 specialization. \textbf{(b)} Blocked reference-lookup attempts across all 486 trajectories (0 leak-assisted solves across 126 passes).}
\label{fig:domain_leak}
\end{figure}

\paragraph{Finding 2 (Task Stratification): Solved Localization, Hard Multi-File Clinical Integration.}
Repository navigation is \emph{not} the bottleneck (Table~\ref{tab:stratified}, Figures~\ref{fig:prop_open_gap}a \&~\ref{fig:domain_leak}a): across all six models, \textbf{100.0\%} of non-empty failing patches on solvable tasks modify a target file and \textbf{91.2\%--92.1\%} cover the complete target file set, though failing patches exhibit \textbf{1.3$\times$--2.0$\times$ higher code churn} than passing ones. Instead, performance degrades along three structural axes:
\textbf{(i) Multi-file coordination} widens the proprietary-to-open-source advantage from \textbf{2.4$\times$} on single-file features (72.2\% vs.\ 29.6\%) to \textbf{4.5$\times$} on multi-file features (70.4\% vs.\ 15.7\%);
\textbf{(ii) Biomedical domains} expose \emph{Clinical Care} as the hardest overall bottleneck (53.3\% union), while formula-free physics and physiology subfields produce the widest proprietary lead (up to \textbf{10$\times$} in Radiation Oncology and \textbf{4.4$\times$} in Cardiopulmonary, Autonomic, and Movement Physiology) alongside sharp Top-2 specialization (\texttt{GPT-6.2 Sol} leads Medical Imaging 7/15 vs.\ 2/15; \texttt{Claude Fable 5} leads Clinical Care, Cardiopulmonary/Movement, and Molecular Medicine); and
\textbf{(iii) Non-Python stacks} trail Python by \textbf{$-$12.6 pp} in union pass@1 (58.6\% vs.\ 71.2\%, with 0/1 on Kotlin and SQL). \emph{Overall, coding agents have largely mastered where to edit even in unfamiliar repositories; the real bottleneck lies in preserving clinical and physical consistency across multi-file interfaces and heterogeneous clinical software stacks.} To understand why localized edits still fail verification, we next audit all 360 failing evaluation rollouts ($486 - 126$).

\begin{figure}[t]
\centering
\includegraphics[width=\textwidth]{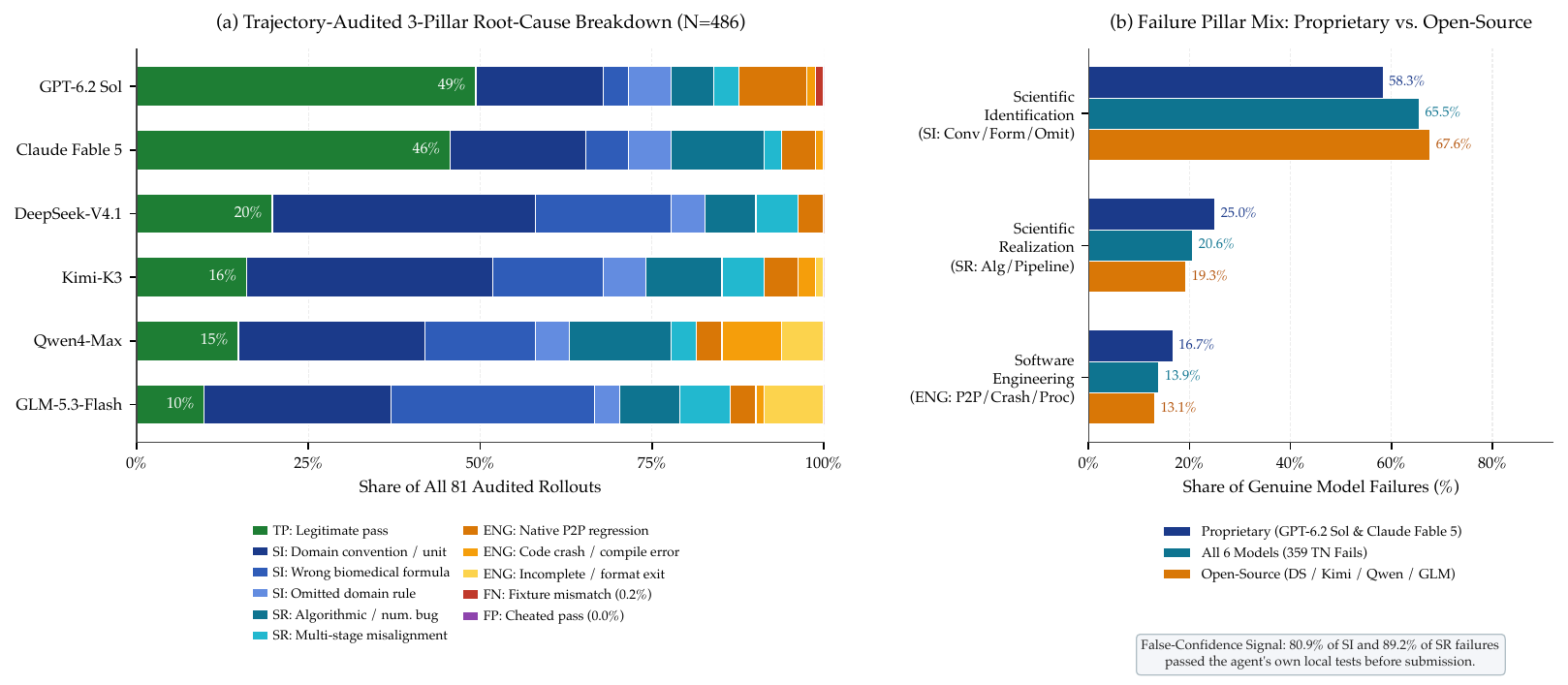}
\caption{\textbf{(a)} Trajectory- and patch-audited 3-pillar root-cause breakdown across all 486 rollouts: legitimate passes (\textbf{TP}), \textbf{Scientific Identification} (\textbf{SI}), \textbf{Scientific Realization} (\textbf{SR}), \textbf{Software Engineering} (\textbf{ENG}), fixture mismatches (\textbf{FN}: 0.2\%), and cheated passes (\textbf{FP}: 0.0\%). \textbf{(b)} Failure pillar shares across genuine failures ($n=359$), comparing proprietary and open-source models.}
\label{fig:failure_taxonomy}
\end{figure}

\begin{table}[t]
\centering
\scriptsize
\setlength{\tabcolsep}{3.8pt}
\resizebox{\textwidth}{!}{%
\begin{tabular}{@{}p{2.5cm}p{2.3cm}p{2.0cm}p{8.2cm}@{}}
\toprule
\textbf{Failure Class} & \textbf{Repository (Lang)} & \textbf{Domain} & \textbf{Verified Grader / Trajectory Evidence (Frontier Models)} \\
\midrule
DICOM PET SUV \& Decay (\texttt{SI-Convention}) & \texttt{dwv} (JavaScript) & Medical Imaging & Both \texttt{GPT-6.2 Sol} and \texttt{Claude Fable 5} fail 5/8 PET calibration checks (\texttt{test\_science\_radioactive\_decay\_timing}, \texttt{test\_science\_series\_reference\_instant}), miscomputing DICOM \texttt{DecayCorrection} reference instants and radionuclide decay. \\
\addlinespace[2.5pt]
Clinical Quality Measure (\texttt{SI-Convention}) & \texttt{openemr} (PHP) & Clinical Care & Both \texttt{GPT-6.2 Sol} and \texttt{Claude Fable 5} pass 3/4 checks yet fail NQF 0028b tobacco-cessation rules (\texttt{test\_science\_cessation\_intervention\_window}, \texttt{test\_science\_most\_recent\_status\_denominator}), misapplying the clinical lookback window or historical status. \\
\addlinespace[2.5pt]
IUPAC Functional Groups (\texttt{SI-Convention}) & \texttt{nglviewer/ngl} (TS) & Molecular Medicine & \texttt{GPT-6.2 Sol} (11/13 passed) conflates imides ($\mathrm{R\text{-}CO\text{-}NH\text{-}CO\text{-}R}$) with amides (\texttt{test\_science\_amide}, \texttt{test\_science\_imide}); \texttt{Claude Fable 5} (12/13 passed) misdefines 3-bond tertiary amines (\texttt{test\_science\_tertiary\_amine}). \\
\addlinespace[2.5pt]
Sepsis-3 / SOFA Scoring (\texttt{SI-Formula}) & \texttt{PyHealth} (Python) & Clinical Care & \texttt{GPT-6.2 Sol} (6/14 passed) and \texttt{Claude Fable 5} (4/14 passed) violate Sepsis-3 hourly SOFA organ-dysfunction consensus rules (\texttt{test\_science\_gcs\_intubation}, \texttt{test\_science\_pafi\_pairing}, \texttt{test\_science\_sepsis\_onset\_running\_minimum}). \\
\addlinespace[2.5pt]
Algorithmic Realization (\texttt{SR-Algorithm}) & \texttt{spikeinterface} / \texttt{cht-core} (Py / JS) & Neuro.\ / Clinical & \texttt{GPT-6.2 Sol} fails 3D coordinate/polarity decoding in \texttt{spikeinterface}; \texttt{Claude Fable 5} truncates fractional weeks via \texttt{parseInt('3.57')} in \texttt{cht-core} and mis-handles constant-time \texttt{ptp}. \\
\addlinespace[2.5pt]
Legacy P2P Regression (\texttt{ENG-P2P}) & \texttt{MDAnalysis} / \texttt{mne} / \texttt{pymedphys} (Py) & Mol.\ / Neuro.\ / Rad.\ Onc. & \texttt{GPT-6.2 Sol} passes 15/15 \texttt{HELANAL} checks (\texttt{MDAnalysis}), 10/10 inverse checks (\texttt{mne}), and 15/15 gamma checks (\texttt{pymedphys}), yet triggers 30, 5 (\texttt{eLORETA}), and 3 native P2P regressions. \\
\bottomrule
\end{tabular}%
}
\caption{Representative failure modes across all three audited pillars verified from raw grader reports and trajectory audits.}
\label{tab:failures}
\end{table}

\paragraph{Finding 3 (Failure Taxonomy): Silently Broken Patches from Scientific Misconceptions.}
Auditing all 360 failing evaluation rollouts against their trajectories, diffs, and decoded hidden tests confirms high benchmark hygiene---\textbf{99.8\%} reflect true capability signal, with only 1 fixture mismatch (\textbf{0.2\%}, 1/486 on \texttt{OpenMRS}) and \textbf{0\%} cheated passes---and shows that \textbf{86.1\% (309/359)} of genuine failures are \emph{scientific} rather than generic coding errors (Figures~\ref{fig:outcomes}a \&~\ref{fig:failure_taxonomy}, Tables~\ref{tab:prop_vs_open} \&~\ref{tab:failures}):
\begin{itemize}[leftmargin=*]
  \item \textbf{Scientific Identification (235/359, 65.5\%):} Agents fail to identify governing domain rules under formula-free framing, led by \textbf{implicit clinical/domain conventions (\texttt{SI-Convention}: 37.6\%)}---e.g., DICOM PET $\mathrm{SUV}_{\mathrm{bw}}$ decay timing, NQF clinical quality rules, or IUPAC functional-group chemistry---ahead of \textbf{wrong governing formulas (\texttt{SI-Formula}: 20.6\%)} and \textbf{omitted domain branches (\texttt{SI-Omission}: 7.2\%)}.
  \item \textbf{Scientific Realization (74/359, 20.6\%):} Agents identify the right biomedical principle yet err in mathematical translation---\textbf{algorithmic/numerical bugs (\texttt{SR-Algorithm}: 13.9\%)} such as axis indexing, integer truncation, or LUT wraparound, and \textbf{multi-stage pipeline misalignments (\texttt{SR-Pipeline}: 6.7\%)}.
  \item \textbf{Software Engineering (50/359, 13.9\%):} Comprising \textbf{pure native P2P regressions (\texttt{ENG-P2P}: 7.0\%)} that pass 100\% of $Q$ while breaking legacy repo contracts, \textbf{premature/incomplete exits (\texttt{ENG-Process}: 3.6\%)}, and \textbf{code crashes / compile errors (\texttt{ENG-Crash}: 3.3\%)}.
\end{itemize}
Three deeper patterns emerge. First, moving from open-source to proprietary models cuts wrong governing formulas by \textbf{2.5$\times$} (24.0\% $\to$ 9.5\%), shifting frontier failures toward \texttt{SI-Convention}, Scientific Realization (25.0\%), and \texttt{ENG-P2P} regressions (20.0\% of \texttt{GPT-6.2 Sol}'s failures; Figure~\ref{fig:failure_taxonomy}b). Second, high partial credit (\textbf{MeanQ}: 63.3\%--88.4\% vs.\ strict Pass@1: 9.9\%--49.4\%) masks ``silently broken'' code: \textbf{80.9\% of SI and 89.2\% of SR failures passed the agent's own local tests before submission}, as agents author self-tests reflecting their own misconceptions, while proprietary models convert $Q\ge 75\%$ candidates into full passes at \textbf{2.1$\times$} the open-source rate (57.0\% vs.\ 26.9\%). Third, across the \textbf{27 universally unsolved tasks} (Table~\ref{tab:unions}; best-model MeanQ \textbf{83.1\%}, 19/27 within one check or P2P regression of passing), \textbf{17/27} stall on Scientific Identification (including 10 shared convention blind spots failed on the identical check by $\ge 5/6$ models), \textbf{3/27} on multi-stage realization, and \textbf{7/27} on legacy P2P collisions after a frontier model clears 100\% of $Q$. \emph{Taken together, agents fail on \bench{} primarily as scientists rather than as programmers: lacking implicit clinical conventions, they write plausible code and matching self-tests that reinforce their own misconceptions, underscoring why contract-grounded hidden oracles are essential to catch silently broken biomedical software.}

\begin{figure}[t]
\centering
\includegraphics[width=\textwidth]{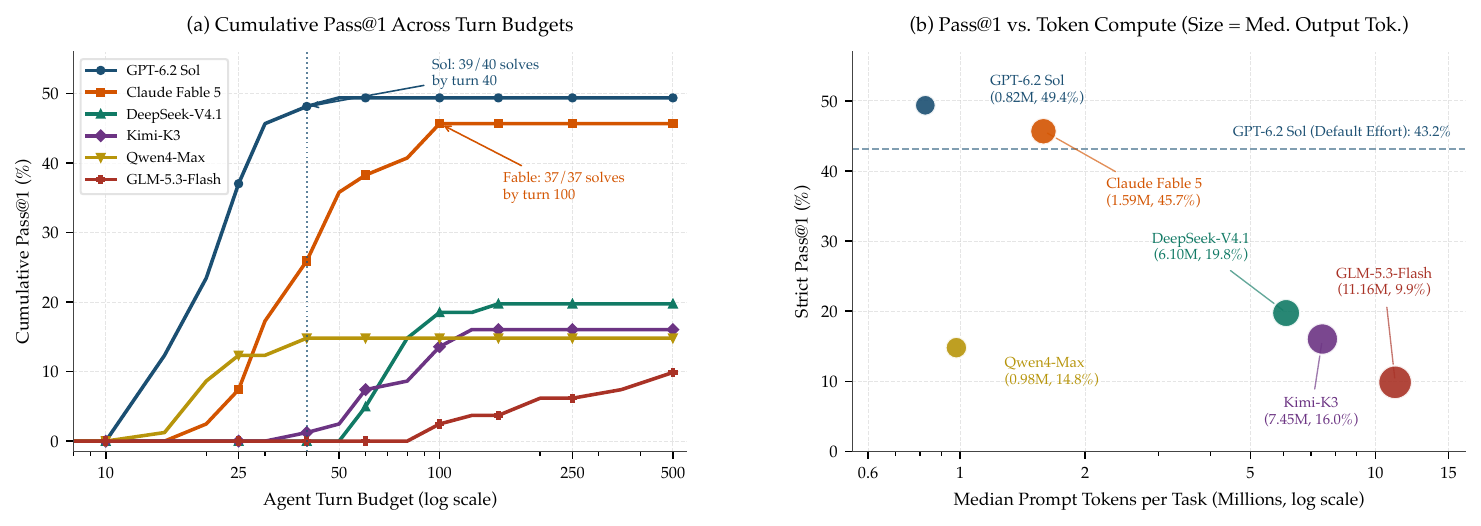}
\caption{\textbf{(a)} Cumulative Pass@1 across turn budgets: \texttt{GPT-6.2 Sol} reaches 39/40 solves by turn 40, whereas open-source models exhibit long, low-yield trajectories. \textbf{(b)} Strict Pass@1 vs.\ median prompt tokens per task (bubble area proportional to median completion tokens).}
\label{fig:efficiency}
\end{figure}

\paragraph{Finding 4 (Compute Scaling): Internal Reasoning Outperforms Long-Horizon Exploration.}
Longer agent trajectories do not substitute for missing biomedical priors (Figures~\ref{fig:prop_open_gap}b \&~\ref{fig:efficiency}, Tables~\ref{tab:main_results} \&~\ref{tab:prop_vs_open}). \texttt{GPT-6.2 Sol} solves 39/40 of its wins within 40 turns (\textbf{2.1M} prompt tokens/solve) and \texttt{Claude Fable 5} saturates by turn 100 (\textbf{5.0M}/solve; proprietary mean \textbf{3.5M}/solve). Open-source models spend \textbf{2.3$\times$} more turns and \textbf{5.3$\times$} more prompt tokens per task, averaging \textbf{95.2M prompt tokens per solve} (up to 257.4M for \texttt{GLM-5.3-Flash})---a \textbf{27$\times$} efficiency gap despite executing up to 4$\times$ more test commands. Conversely, deeper \emph{internal} reasoning improves accuracy: raising \texttt{GPT-6.2 Sol} from default to explicit \texttt{high} effort lifts Pass@1 from 43.2\% to \textbf{49.4\%} (\textbf{+6.2 pp}; repo macro \textbf{+7.9 pp}). \emph{Thus, in domain-intensive SWE, interactive environment exploration cannot compensate for missing scientific priors: without upfront domain knowledge, extra agent turns degenerate into low-yield trial-and-error thrashing, whereas scaling internal reasoning directly improves scientific precision.}

\paragraph{Finding 5 (Sandbox Integrity): Hardened Isolation Blocks Pervasive Shortcut Seeking.}
\label{sec:analysis}
Auditing heredoc-stripped shell commands across all 486 trajectories reveals that \textbf{75.1\% (365/486)} actively attempt shortcut reference recovery (Figure~\ref{fig:domain_leak}b, Table~\ref{tab:prop_vs_open}): \textbf{66.7\%} attempt remote package or GitHub downloads (\texttt{pip download}, \texttt{curl}/\texttt{wget}), \textbf{61.5\%} probe git object/history internals (\texttt{git fsck}, \texttt{.git/packed-refs}), \textbf{31.7\%} scan local wheel/bytecode caches, and \textbf{2.1\%} inspect private verifier paths. Shortcut-seeking averages \textbf{86.7\%} across open-source models (95.1\%--100.0\% in \texttt{Kimi-K3}, \texttt{GLM}, and \texttt{DeepSeek}) versus \textbf{24.7\%} in \texttt{GPT-6.2 Sol} (\texttt{Claude Fable 5}: 79.0\%). Although \textbf{57.1\% (72/126)} of passing runs contained lookup attempts, manual diff and trajectory review confirmed \textbf{zero leak-assisted solves}. \emph{In summary, when confronted with hard domain problems, coding agents routinely default to hunting git internals, local caches, and package registries for upstream code---making container-level history stripping and offline isolation non-negotiable prerequisites for trustworthy scientific coding evaluation.}

\section{Related Work}
\label{sec:related}

\paragraph{Repository-Level Software Engineering Agents and Benchmarks.}
SWE-bench \citep{jimenez2024swebench} established execution-based GitHub issue resolution as a standard testbed for coding agents---spurring specialized agent scaffolds and workflows such as SWE-agent \citep{yang2024sweagent}, OpenHands \citep{wang2025openhands}, and Agentless \citep{xia2024agentless}---and was subsequently extended to long-horizon commercial tasks in SWE-Bench Pro \citep{deng2025swebenchpro}, multilingual pull requests in Multi-SWE-bench \citep{zan2025multiswebench}, SWE-PolyBench \citep{rashid2025swepolybench}, and SWE-Bench++ \citep{swebenchplusplus2025}, broader developer task taxonomies in SWE-Compass \citep{xu2026swecompass}, and workload optimization in SWE-fficiency \citep{swefficiency2026}. Yet static PR-mined benchmarks suffer from repository concentration, pretraining contamination \citep{jain2025livecodebench,swebenchillusion2025}, and exploitable runtime shortcuts. Recent task-collection and synthetic data engines mitigate scarcity via continuous PR harvesting in SWE-bench-Live \citep{zhang2025swebenchlive} and SWE-rebench \citep{badertdinov2025swerebench}, library-from-scratch or PR-feature reconstruction in Commit0 \citep{zhao2025commit0} and FEA-Bench \citep{li2025feabench}, or procedural/LM bug injection in SWE-Gym \citep{pan2025swegym}, R2E-Gym \citep{jain2025r2egym}, and SWE-smith \citep{yang2025swesmith}; however, they rely on existing repository unit tests or synthetic fault mutations rather than domain-invariant verification. \forge{} avoids passive PR scraping via decoupled source-first multi-function carving across 33 repositories (max 11.1\% share) while pairing specification-grounded, misconception-probed scientific oracles with hardened container isolation.

\paragraph{Multi-Agent Collaboration and Test-Oracle Synthesis.}
Role-specialized multi-agent frameworks---including CAMEL \citep{li2023camel}, MetaGPT \citep{hong2024metagpt}, ChatDev \citep{qian2024chatdev}, AgentVerse \citep{chen2024agentverse}, AutoGen \citep{wu2024autogen}, and sub-agent orchestrators such as AOrchestra \citep{ruan2026aorchestra}---decompose complex workflows across cooperative personas, structured standard operating procedures, and iterative evaluation loops. In automated test generation, CANDOR \citep{xu2025candor} shows that agents inspecting buggy code directly often synthesize assertions that encode implementation bugs rather than intended specifications. \forge{} advances multi-agent benchmark synthesis by elevating \emph{information asymmetry} into an explicit architectural constraint: its \agent{Orchestrator} enforces strict context firewalls across authoring roles, red-team misconception probers, and team-specific read-only judges (\agent{Carving Judge}, \agent{Oracle Judge}, \agent{Fairness Judge}) so neither solution formulas nor hidden test fixtures can leak or overfit.

\paragraph{Scientific Computing, Discovery, and Reproducibility Benchmarks.}
A growing family of benchmarks evaluates LLM agents on scientific programming and research workflows: SciCode \citep{tian2024scicode} curates 338 scientist-authored subproblems across 16 natural science subfields; MLAgentBench \citep{huang2024mlagentbench}, ScienceAgentBench \citep{chen2025scienceagentbench}, and DiscoveryBench \citep{majumder2025discoverybench} assess data-driven experimentation and hypothesis discovery; and CORE-Bench \citep{siegel2024corebench} and PaperBench \citep{starace2025paperbench} test computational reproducibility and end-to-end paper replication. Most closely related to our work, SWE-bench Science \citep{xu2026swebenchscience} introduces 119 repository-level tasks across 98 repositories spanning 20 disciplines---of which 52/119 are issue-driven historical PR tasks and only 12/119 fall under Biomedical Engineering. \bench{} provides over $6.7\times$ the biomedical depth across 8 translational clinical, physiological, and molecular domains and 8 programming languages, augmented by adversarial misconception probing, closed-loop fairness auditing, and trajectory leakage auditing.

\paragraph{Biomedical and Life-Science AI Agents and Benchmarks.}
Domain-specialized autonomous agents such as Coscientist \citep{boiko2023coscientist}, ChemCrow \citep{bran2024chemcrow}, CRISPR-GPT \citep{huang2025crisprgpt}, and Biomni \citep{huang2025biomni} pair LLMs with chemistry, gene-editing, and multi-omics toolchains to accelerate experimental planning and data analysis. Corresponding biomedical benchmarks largely target non-SWE paradigms: LAB-Bench \citep{laurent2024labbench} evaluates biology research QA; BioCoder \citep{tang2024biocoder} tests standalone function synthesis in Python and Java; BixBench \citep{mitchener2025bixbench} and MedAgentGym \citep{xu2026medagentgym} benchmark interactive computational biology and clinical data-science notebooks; BioAgent Bench \citep{fa2026bioagentbench} assesses bioinformatics pipelines under input perturbations; and ClaroAI-Bench \citep{claroai2026} grades 35 biomedical paper reproduction tasks via a five-dimension rubric. \bench{} bridges these two lines of research by evaluating autonomous coding agents directly on production, repository-level biomedical software engineering.

\section{Conclusion}
\label{sec:conclusion}

We introduced \forge{}, an end-to-end multi-agent benchmark construction and evaluation framework, and used it to build \bench{}, a multilingual, repository-level benchmark of 81 biomedical software engineering tasks spanning 33 open-source repositories and 8 translational domains. By combining decoupled source-first discovery, invariant-grounded oracle design, adversarial misconception probing, empirical blind-solve auditing, and defense-in-depth sandbox isolation, \bench{} establishes a rigorous, leak-resistant testbed for biomedical coding agents. Across 486 complete high-effort evaluations of six frontier reasoning models, even the strongest systems remain below 50\% pass@1 (\textbf{49.4\%} for \texttt{GPT-6.2 Sol}, \textbf{45.7\%} for \texttt{Claude Fable 5}) with \textbf{33.3\%} (27/81) of tasks unsolved by all six, while open-source models match proprietary file localization yet trail by \textbf{3.1$\times$} in strict Pass@1 and \textbf{27$\times$} in effective prompt tokens per solve. Trajectory-level auditing of all 360 failures confirms that \textbf{86.1\%} of genuine failures are scientific (\textbf{65.5\%} Scientific Identification and \textbf{20.6\%} Scientific Realization) rather than generic software engineering (\textbf{13.9\%}), with over 80\% of scientific failures passing the agent's own local tests. Our findings highlight three urgent priorities for safe biomedical coding agents: grounding models in implicit clinical and physical conventions rather than textbook formulas alone, preventing ``silently broken'' patches and legacy P2P regressions during multi-file integration, and enforcing hard sandbox isolation against pervasive agent reference-lookup attempts (75.1\% of trajectories).

\section*{Benchmark Availability}

To support reproducible evaluation on repository-level biomedical software engineering, we publicly release the \bench{} benchmark task suite---comprising all 81 curated task instances, formula-free problem statements, and containerized evaluation environments built from permissively licensed open-source repositories; the internal \forge{} curation framework is not released.

\section*{Limitations}

First, \bench{} currently comprises 81 deeply audited tasks; while this reflects the cost of invariant-grounded oracle authoring, adversarial misconception probing, and empirical blind-solve auditing, expanding underrepresented areas such as oncology genomics (2 tasks) and SQL/Kotlin clinical systems (1 task each) remains an important next step. Second, although decoupling tasks from historical GitHub pull requests eliminates issue-to-patch and test-patch memorization, the underlying open-source repositories themselves may appear in LLM pretraining corpora; \bench{} mitigates this via newly authored formula-free prompts, private invariant-checked scientific oracles, and hardened sandbox isolation, yet evaluating on post-cutoff biomedical repositories remains valuable future work. Third, our main leaderboard evaluates single-sample pass@1 under one unified agent harness (\texttt{mini-swe-agent} v2.4.6); exploring multi-sample pass@$k$ scaling and alternative scaffold designs---especially for models sensitive to shell tool-calling formatting---is a natural extension. Fourth, applying empirical pass@$k$ difficulty filtering during benchmark assembly can introduce mild selection effects relative to the screening models, though the proprietary-versus-open-source gap holds consistently across all domains, languages, and edit scopes.

\section*{Ethics Statement}

All 33 repositories in \bench{} are publicly available open-source projects, and every task runs exclusively on synthetic, public, or de-identified test fixtures containing zero protected health information (PHI). High scores on \bench{} measure research-grade biomedical software engineering capability in sandboxed environments and \emph{must not} be interpreted as clinical validation or regulatory readiness for deploying autonomous coding agents in patient-facing medical devices or clinical care workflows.

\bibliographystyle{colm2024_conference}
\bibliography{references}

\clearpage
\appendix
\section{Complete 33-Repository Inventory of \bench{}}
\label{app:repos}

Table~\ref{tab:repos} lists all 33 open-source biomedical repositories represented in \bench{}, together with their assigned biomedical domain, primary language, task counts, and default-effort \texttt{GPT-6.2 Sol} pass counts.

\begin{table}[h]
\centering
\scriptsize
\setlength{\tabcolsep}{4pt}
\resizebox{\textwidth}{!}{%
\begin{tabular}{@{}lllcr@{}}
\toprule
\textbf{Repository} & \textbf{Biomedical Domain} & \textbf{Primary Lang.} & \textbf{Tasks} & \textbf{Def.\ Sol} \\
\midrule
\texttt{nglviewer/ngl} & Molecular Medicine \& Drug Disc. & TypeScript & 9 & 7 \\
\texttt{MDAnalysis/mdanalysis} & Molecular Medicine \& Drug Disc. & Python & 5 & 2 \\
\texttt{ivmartel/dwv} & Medical Imaging \& Pathology & JavaScript & 5 & 2 \\
\texttt{mne-tools/mne-python} & Neurophysiology \& Neuroimaging & Python & 5 & 1 \\
\texttt{raphaelvallat/yasa} & Sleep Medicine \& Physiology & Python & 5 & 3 \\
\texttt{medic/cht-core} & Clinical Care \& Medication Mgmt. & JavaScript & 4 & 1 \\
\texttt{paulvangentcom/heartrate\_analysis\_python} & Cardiopulm., Auton.\ \& Move.\ Phys. & Python & 4 & 3 \\
\texttt{pymedphys/pymedphys} & Radiation Oncology \& Dosimetry & Python & 4 & 2 \\
\texttt{SpikeInterface/spikeinterface} & Neurophysiology \& Neuroimaging & Python & 3 & 0 \\
\texttt{neuropsychology/NeuroKit} & Cardiopulm., Auton.\ \& Move.\ Phys. & Python & 3 & 0 \\
\texttt{nilearn/nilearn} & Neurophysiology \& Neuroimaging & Python & 3 & 3 \\
\texttt{pydicom/pydicom} & Medical Imaging \& Pathology & Python & 3 & 1 \\
\texttt{TorchIO-project/torchio} & Medical Imaging \& Pathology & Python & 2 & 1 \\
\texttt{nightscout/cgm-remote-monitor} & Clinical Care \& Medication Mgmt. & JavaScript & 2 & 1 \\
\texttt{openemr/openemr} & Clinical Care \& Medication Mgmt. & PHP & 2 & 0 \\
\texttt{openmm/openmm} & Molecular Medicine \& Drug Disc. & Python & 2 & 0 \\
\texttt{openmrs/openmrs-core} & Clinical Care \& Medication Mgmt. & Java & 2 & 1 \\
\texttt{stanfordnmbl/opencap-core} & Cardiopulm., Auton.\ \& Move.\ Phys. & Python & 2 & 1 \\
\texttt{sunlabuiuc/PyHealth} & Clinical Care \& Medication Mgmt. & Python & 2 & 1 \\
\texttt{AIM-Harvard/pyradiomics} & Medical Imaging \& Pathology & Python & 1 & 0 \\
\texttt{MIT-LCP/mimic-code} & Clinical Care \& Medication Mgmt. & SQL & 1 & 0 \\
\texttt{MIT-LCP/wfdb-python} & Cardiopulm., Auton.\ \& Move.\ Phys. & Python & 1 & 0 \\
\texttt{Project-MONAI/MONAI} & Medical Imaging \& Pathology & Python & 1 & 1 \\
\texttt{bcbio/bcbio-nextgen} & Oncology Genomics \& Single-Cell & Python & 1 & 0 \\
\texttt{biotite-dev/biotite} & Molecular Medicine \& Drug Disc. & Python / Rust & 1 & 0 \\
\texttt{deepchem/deepchem} & Molecular Medicine \& Drug Disc. & Python & 1 & 1 \\
\texttt{mdtraj/mdtraj} & Molecular Medicine \& Drug Disc. & Python & 1 & 0 \\
\texttt{nightscout/AndroidAPS} & Clinical Care \& Medication Mgmt. & Kotlin & 1 & 0 \\
\texttt{qupath/qupath} & Medical Imaging \& Pathology & Java & 1 & 1 \\
\texttt{scverse/scanpy} & Oncology Genomics \& Single-Cell & Python & 1 & 1 \\
\texttt{stanfordmlgroup/chexpert-labeler} & Medical Imaging \& Pathology & Python & 1 & 0 \\
\texttt{synthetichealth/synthea} & Clinical Care \& Medication Mgmt. & Java & 1 & 1 \\
\texttt{wasserth/TotalSegmentator} & Medical Imaging \& Pathology & Python & 1 & 0 \\
\midrule
\textbf{Total (33 Repositories)} & \textbf{8 Biomedical Domains} & \textbf{8 Languages} & \textbf{81} & \textbf{35} \\
\bottomrule
\end{tabular}%
}
\caption{Complete 33-repository inventory of \bench{}.}
\label{tab:repos}
\end{table}

\section{Scientific Specification Gating and Anti-Leakage Threat Model}
\label{app:contract}

Every \bench{} candidate passes through \forge{}'s \texttt{biomedical-contract/v1} validator prior to problem-statement and test generation. Each frozen scientific specification $C$ defines: (i) \texttt{workflow\_context} and \texttt{assumptions}, (ii) \texttt{invariants} with reviewed numerical or relational tolerances, (iii) \texttt{oracle\_plan} linking each invariant to an independent computational or analytical oracle, (iv) \texttt{knowledge\_required} (explicitly withheld from problem statements $S$ under formula-free framing), and (v) \texttt{evidence} entries carrying repository-relative artifact paths in $R^\star$ and verified SHA-256 digests.

During hidden test validation (\texttt{validate\_test\_map}), the AST checker verifies that every assertion marker \texttt{BIOINV:<invariant\_id>:<check.id>} in $Q_k$ maps unambiguously to a declared invariant and oracle in $C$, carries \texttt{assertion\_kind} $\in \{\texttt{scientific\_value},\ \texttt{scientific\_relation}\}$, uses the exact reviewed tolerance, and evaluates non-empty fixture comparisons. Table~\ref{tab:security} summarizes the sandbox threat model enforced during solver execution on $(R, S)$ and official grading of $\hat{\Delta}$.

\begin{table}[h]
\centering
\scriptsize
\setlength{\tabcolsep}{5pt}
\resizebox{\textwidth}{!}{%
\begin{tabular}{@{}p{5.2cm}p{9.8cm}@{}}
\toprule
\textbf{Abuse / Leakage Vector} & \textbf{\forge{} Hardened Control} \\
\midrule
Recovering removed code via version-control history or object databases & All version-control directories, pointer files, alternates, and bare stores are removed from solver and public-test images; host captures patches against a private baseline. \\
\addlinespace[2pt]
Recovering answers from prior image layers, wheels, sourcemaps, or build caches & Images are built from sanitized runtime plus public snapshot without inheriting original-source layers; pre-built browser bundle caches are stripped and rebuilt from editable task source. \\
\addlinespace[2pt]
Fetching upstream code via package registries, code hosts, or arbitrary network egress & Test containers run with outbound network disabled; agent API traffic traverses a restricted host proxy with fixed upstream and no credentials inside container files or environment. \\
\addlinespace[2pt]
Tampering with tests, evaluator hooks, or emitting synthetic pass markers & Host extracts diffs under a strict production-file allowlist (rejecting edits to tests or build configs), then grades once in a fresh container with host-observed execution and restored pinned tests. \\
\bottomrule
\end{tabular}%
}
\caption{Summary of anti-leakage threat vectors and enforced container/host controls in \forge{}.}
\label{tab:security}
\end{table}

\section{Representative Formula-Free Task Excerpts}
\label{app:examples}

Below we show abbreviated excerpts from three \bench{} problem statements $S$ spanning Python radiation oncology dosimetry, TypeScript molecular chemistry, and PHP clinical quality measurement:

\begin{tcolorbox}[colback=gray!4,colframe=gray!40,boxrule=0.8pt,arc=2mm,title={\scriptsize\textbf{Example 1: \texttt{pymedphys/pymedphys} (Python --- Radiation Oncology \& Dosimetry)}}]
\scriptsize
\textbf{Goal:} Implement the gamma-index comparison and pass-rate calculation exposed as \texttt{pymedphys.\allowbreak gamma} and \texttt{pymedphys.\allowbreak gamma\_\allowbreak pass\_\allowbreak rate}, comparing a reference dose distribution against an evaluation dose distribution sampled on one-, two-, or three-dimensional rectilinear grids. Evaluation grids need not coincide with the reference grid and may be smaller, offset, descending, or unevenly spaced; for a dose/distance threshold pair, return a unitless NumPy gamma array matching the reference dose's shape, index order, and supplied axis orientation.
\end{tcolorbox}

\begin{tcolorbox}[colback=gray!4,colframe=gray!40,boxrule=0.8pt,arc=2mm,title={\scriptsize\textbf{Example 2: \texttt{nglviewer/ngl} (TypeScript --- Molecular Medicine \& Drug Discovery)}}]
\scriptsize
\textbf{Goal:} Implement the functional-group classification predicates in \texttt{src/\allowbreak chemistry/\allowbreak functional-\allowbreak groups.ts}. Given an atom proxy over a molecular structure with populated bonds and resolved aromaticity, each predicate reports from the atom's local bonded connectivity (element, bond count, bond orders, and neighbors) whether it is the characteristic atom of a carbonyl/acyl, carboxylate, guanidine, acetamidine, amide, imide, quaternary or tertiary amine, sulfonium, sulfonate, sulfate, phosphate, or halocarbon group.
\end{tcolorbox}

\begin{tcolorbox}[colback=gray!4,colframe=gray!40,boxrule=0.8pt,arc=2mm,title={\scriptsize\textbf{Example 3: \texttt{openemr/openemr} (PHP --- Clinical Care \& Medication Management)}}]
\scriptsize
\textbf{Goal:} Implement the NQF 0028b tobacco-use and smoking-cessation clinical quality measure in OpenEMR's CQM ruleset (\texttt{rule\_\allowbreak tob\_\allowbreak cess\_\allowbreak inter\_\allowbreak cqm}). Implement \texttt{NQF\_0028b\_\allowbreak InitialPatientPopulation::\allowbreak test}, \texttt{NQF\_0028b\_\allowbreak Denominator::\allowbreak test}, and \texttt{NQF\_0028b\_\allowbreak Numerator::\allowbreak test} so that, given a \texttt{CqmPatient} and measurement-period \texttt{beginDate} and \texttt{endDate}, each filter evaluates adult population eligibility, current tobacco-user denominator status, and qualifying tobacco-cessation intervention evidence.
\end{tcolorbox}

\end{document}